\documentclass[prl,twocolumn,superscriptaddress,preprintnumbers,floatfix,nofootinbib]{revtex4-2}
\usepackage[T1]{fontenc}
\usepackage{epsfig}
\usepackage{graphicx}
\usepackage[english]{babel}
\usepackage{hyphenat}
\usepackage{amsmath}
\usepackage{amssymb}
\usepackage{mathtools}
\usepackage{mathrsfs}
\usepackage{slashed}
\usepackage{epstopdf}
\usepackage{xcolor}
\usepackage[normalem]{ulem}
\usepackage{braket}
\usepackage{booktabs}
\definecolor{lcolor}{rgb}{0.,0.0,0.}
\definecolor{citcolor}{rgb}{0,0.,0.5}
\usepackage[breaklinks,colorlinks,urlcolor=blue,citecolor=blue,linkcolor=blue]{hyperref}
\usepackage{multirow}
\usepackage{ltablex}
\usepackage{soul}

\usepackage[e]{esvect}

\newcommand{\secn}[1]{Section~1}
\newcommand{\appn}[1]{Appendix~1}

\long\def\comment#1{ }

\def\and{\quad\text{and}\quad}

\def\0{{\boldsymbol 0}}
\def\1{{\boldsymbol 1}}
\def\p{{\boldsymbol p}}

\def\0{{\boldsymbol 0}}

\def\max{{\rm max}}

\renewcommand{\part}{{\rm part}}
\newcommand{\be}{\begin{equation}}
\newcommand{\ee}{\end{equation}}
\newcommand{\bes}{\begin{subequations}}
\newcommand{\ees}{\end{subequations}}
\newcommand{\bea}{\begin{eqnarray}}
\newcommand{\eea}{\end{eqnarray}}

\newcommand{\nd}{\mathbf{n}}

\def\bea#1\eea{\begin{align}#1\end{align}}
\newcommand{\bef}{\begin{figure}[h!tb]\centering}
\newcommand{\eef}{\end{figure}}

\newcommand{\ew}{\mathcal{W}}
\allowdisplaybreaks

\begin{document}

\title{Generalized energy correlators as probe of medium response to jets}

\author{Liliana Apolinário}
\email{liliana@lip.pt}
\affiliation{LIP, Av. Prof. Gama Pinto 2, 1649-003 Lisboa, Portugal}
\affiliation{Instituto Superior Técnico (IST), Universidade de Lisboa, Av. Rovisco Pais 1, P-1049-001 Lisboa, Portugal}

\author{Andrey V. Sadofyev}
\email{andrey.sadofyev@ehu.eus}
\affiliation{Department of Physics, University of the Basque Country UPV/EHU, P.O. Box 644, 48080 Bilbao, Spain}
\affiliation{EHU Quantum Center, University of the Basque Country UPV/EHU, P.O. Box 644, 48080 Bilbao, Spain}
\affiliation{IKERBASQUE, Basque Foundation for Science, Plaza Euskadi 5, 48009 Bilbao, Spain}

\author{Balbeer Singh}
\email{balbeers@lip.pt}
\affiliation{LIP, Av. Prof. Gama Pinto 2, 1649-003 Lisboa, Portugal}

\begin{abstract}
Disentangling perturbative jet modifications from the medium response remains a major challenge in heavy-ion collisions, as both contributions enter jet observables at overlapping angular scales. We show that energy $\nu$-correlators, a class of generalized energy correlators, provide an additional handle to distinguish these contributions through their dependence on a continuous parameter $\nu$, which controls their sensitivity to different patterns of energy sharing among jet constituents. Decreasing $\nu$ enhances the contribution of the soft, high-multiplicity medium response relative to that of perturbative jet modifications. Combining an analytical model with JEWEL simulations, we demonstrate that the difference between the correlators for jets with and without medium recoils increases substantially as $\nu$ decreases. Our results establish generalized energy correlators as a promising tool to distinguish medium response from perturbative jet modification within a single class of observables.
\end{abstract}

\maketitle

\noindent\textbf{Introduction:} Heavy-ion collisions (HICs) provide a unique setting to study how complex nuclear matter emerges from the elementary constituents of the underlying theory of QCD~\cite{Cao:2020wlm,Apolinario:2022vzg,ALICE:2022wpn,Arslandok:2023utm}. The matter produced in these collisions undergoes a multiphase evolution before eventually converting into the final-state hadrons observed in the detector. However, none of these intermediate states are directly accessible experimentally. Thus, the details of matter formation and evolution must instead be reconstructed from correlations in the asymptotic final states, making the identification of observables that retain sensitivity to different stages of the evolution a central problem in the field \cite{ALICE:2022wpn,Harris:2023tti,Heinz:2013th,Apolinario:2022vzg,Arslandok:2023utm}.

Jets provide a natural tool to access this information, carrying imprints of their dynamical interaction with the matter~\cite{Cao:2020wlm,Apolinario:2022vzg,ALICE:2022wpn,Arslandok:2023utm,Apolinario:2024equ}. These interactions disturb the evolution of parton distributions inside a jet relative to jets developing in vacuum, while also transferring energy and momentum to the bulk and generating a medium response. The measured jets therefore contain contributions of different physical origins: a perturbative cascade modified by interactions with the matter, conventionally separated into vacuum-like and medium-induced components, and a soft response carrying the energy deposited into the matter. Thus, separating these contributions is essential for using jets to construct a tomographic picture of nuclear matter \cite{Apolinario:2022vzg}.

Recently, in-jet energy correlators (ECs) have been suggested as a natural tool to probe the different scales entering jet substructure in HICs, see e.g. \cite{Andres:2022ovj,Barata:2023bhh%,Mehtar-Tani:2026bmr
}. Defined directly in terms of asymptotic energy-flow operators~\cite{Basham:1978zq,Basham:1978bw,Sveshnikov:1995vi,Tkachov:1995kk,Korchemsky:1999kt,Hofman:2008ar}, ECs connect experimentally measured energy distributions to correlation functions in the underlying quantum field theory, for a review see \cite{Moult:2025nhu%,Liu:2026kal
}. Their applications to jets indicate sensitivity both to in-medium jet modification during the different stages of the matter evolution and to the collective response of the matter, see e.g. \cite{Andres:2022ovj,Barata:2023bhh,Andres:2023xwr,Barata:2025uxp,Barata:2025zku,Zhao:2025ogc,Kudinoor:2026wcs,Xing:2024yrb,Apolinario:2025vtx,Liu:2025ufp,Singh:2025scb,Barata:2024wsu,Singh:2024vwb,Ke:2025ibt,Yang:2023dwc,Bossi:2024qho,Barata:2024ukm,Barata:2025fzd,Yang:2025dqu,Yang:2026bsk,Yi:2026fpw,Bossi:2026mdz}. In particular, the wake can generate a sizeable contribution to ECs and characteristic angular structures, competing with other medium-induced effects. However, the variety of contributions to the ECs, ranging from perturbative in-medium modification of jets to the response of the matter, tend to mix, see e.g. the discussion in \cite{Barata:2025fzd}, and separating them requires further parameter scans.

In this Letter, we continue developing the EC toolkit in HICs, focusing on generalized ECs and, in particular, on energy $\nu$-correlators (E$\nu$Cs) \cite{Chen:2020vvp,Budhraja:2024tev,Alipour-fard:2024szj,Budhraja:2025ulx,Singh:2026qsa}, which provide a tunable probe of soft and hard components of jet substructure. In these observables, the continuous parameter $\nu$ controls the sensitivity to different patterns of energy sharing, distinguishing configurations dominated by a few energetic particles from those in which the energy is distributed among many soft particles. 

\noindent\textbf{Generalized ECs:} E$\nu$Cs extend the notion of projected multi-point energy correlators to a noninteger number of points through analytic continuation \cite{Chen:2020vvp}. Here, we focus on E$\nu$Cs with the angular projection introduced in \cite{Alipour-fard:2024szj} and with $\nu>0$. Their final-state definition reads
\begin{equation}
\!\!\!\!\!\frac{d\Sigma^{[\nu]}}{d\Delta R}=\frac{1}{\sigma}\!\int\! d\sigma\!\sum_{m,\{i\}_m}\sum_{k\in\{i\}_m}\!\!\!
\ew_m^{(k)}(\{i\}_m)\,\delta\big(\Delta R-\Delta R_{k}\big)
\label{eq:jewel}
\end{equation}
where $\sigma$ is the cross section, the summation runs over all sets $\{i\}_m$ of $m$ particles in the jet, and $\Delta R_{k}=\max_{l\in\{i\}_m}\Delta R_{kl}$ is the largest angular separation between particle $k$ and the other particles of the set $\{i\}_m$, with $\Delta R_{kl}^2=(y_k-y_l)^2+(\phi_k-\phi_l)^2$ in rapidity and azimuth. The particle-resolved energy weights are given by $\ew_m^{(k)}=\frac{z_k}{\nu}\frac{\partial}{\partial z_k}\ew_m^{[\nu]}$, where the generalized energy weights read~\cite{Chen:2020vvp,Budhraja:2024tev}
\begin{align}
\ew_m^{[\nu]}(\{i\}_m)=
\sum_{T\subseteq\{i\}_m}(-1)^{m-|T|}
\left(\sum_{j\in T}z_j\right)^\nu\,,
\end{align}
with $z_i=p_{T,i}/\sum_{j\in J}p_{T,j}$, where $J$ denotes the set of all jet constituents, and $T$ running over all subsets of $\{i\}_m$. Since $\ew_m^{[\nu]}$ is homogeneous of degree $\nu$ in the energy fractions, $\sum_{k\in\{i\}_m}\ew_m^{(k)}=\ew_m^{[\nu]}$, which for a pair yields $\ew_2^{[\nu]}(i,j)=(z_i+z_j)^\nu-z_i^\nu-z_j^\nu$.

To proceed with an analytical description of generalized ECs, it is instructive to focus on the pair contribution to E$\nu$Cs, which we refer to as the $\nu$-EEC. Indeed, the pair contribution captures the leading-order perturbative result, providing a natural starting point for an analytical comparison of perturbative radiation and medium response. Since for generic $\nu$ the pair weight cannot be decomposed into a finite sum of products of single-particle energy weights, we retain the energy resolution of the individual detectors. Relying on the existence of a particle description of the asymptotic states, we introduce the energy-resolved number flow $\mathcal{N}(E,\nd)|X\rangle=\sum_{i\in X}\delta(E-E_i)\,\delta^2(\nd-\nd_i)|X\rangle$, which counts hadrons with energy $E$ moving in direction $\nd$. The ordinary energy flow is then given by its first moment $\mathcal{E}(\nd)=\int dE\,E\,\mathcal{N}(E,\nd)$.

\noindent\textbf{Decomposition of $\nu$-EEC:} In our analytical treatment, we consider an in-medium jet at midrapidity, approximating its energy by $p_t$ and the energy fractions by $z_i=E_i/p_t$. For a given collision event, the $\nu$-EEC evaluated in the many-body final state containing the jet reads
\begin{equation}
\!\!\!\!\frac{d\Sigma_2^{[\nu]}}{d\cos\theta}=\frac{1}{2}\!\int dx\, \ew_2^{[\nu]}(z_1,z_2)\,
\delta(\nd_1\cdot\nd_2-\cos\theta)\big\langle\mathcal{N}_1\mathcal{N}_2\big\rangle,
\label{eq:Nform}
\end{equation}
where $dx=dx_1\,dx_2$ with $dx_i=dE_i\,d\Omega_i$ and $\mathcal{N}_a\equiv\mathcal{N}(E_a,\nd_a)$. The expectation values are taken in the given many-body state, prior to any averaging over events. Since the correlator is linear in $\langle\mathcal{N}_1\mathcal{N}_2\rangle$, the decomposition $\big\langle\mathcal{N}_1\mathcal{N}_2\big\rangle=\langle\mathcal{N}_1\rangle\langle\mathcal{N}_2\rangle+\big\langle\delta\mathcal{N}_1\,\delta\mathcal{N}_2\big\rangle$, with $\delta\mathcal{N}=\mathcal{N}-\langle\mathcal{N}\rangle$, separates the $\nu$-EEC into a disconnected part determined by the single-hadron distribution and a connected part encoding correlations beyond it. The predominantly classical nature of the medium response in jet simulations in HIC, see~\cite{Bossi:2024qho,Yang:2023dwc} for recent discussions, motivates retaining only its disconnected contribution~\cite{Barata:2024ukm,Barata:2025fzd}. Further considerations of ECs in many-body states beyond the disconnected contribution can be found in~\cite{Chicherin:2023gxt,Cuomo:2025pjp,Barata:2026pgh,Grassi:2026tdb,Peng:2026qxz,Barata:2026aak}.
 
With the medium response and the perturbative contribution both accessible analytically to some extent, it is instructive to examine their relative importance in the $\nu$-EEC. Since both components eventually hadronize, this requires understanding not only how much energy they carry but also how this energy is shared among the final-state particles. The role of multiplicity can be illustrated already at the level of a microscopic decay process. As a toy model, one may consider a heavy scalar of mass $M$ decaying into $2N$ massless scalars, $h\to 2N$. Assuming a momentum-independent decay amplitude and introducing the differential decay width $d\Gamma$, one may readily write
\begin{align}
&\frac{d\Sigma_2^{[\nu]}}{d\cos\theta}
=\sum_{i<j}\frac{1}{\Gamma}\int d\Gamma\,\ew_2^{[\nu]}(z_i,z_j)\,
\delta\big(\nd_i\cdot\nd_j-\cos\theta\big)\nonumber\\
&\quad=N^{2-\nu}\,\frac{(\nu-1)(6+\nu)\,\Gamma(2+\nu)}{6\cdot 2^{2\nu}}\,+\mathcal{O}(N^{1-\nu}),
\label{eq:toy}
\end{align}
where $z_i=E_i/M$ and we have kept the leading large-$N$, small-angle contribution. In this limit, the two-particle distribution factorizes, with correlations due to energy-momentum conservation suppressed by an additional power of $1/N$.

This provides a way to qualitatively compare components with different patterns of energy sharing. For a component carrying total energy $E_a$ distributed among $N_a$ particles, the disconnected contribution to the $\nu$-EEC scales as $N_a^{2-\nu}\big(\frac{E_a}{p_t}\big)^\nu$, where $N_a^2$ counts pairs and $N_a^{-\nu}$ follows from the homogeneity of the energy weight. The relative importance of soft and hard components of the disconnected contribution can be estimated as
\begin{align}
\frac{d\Sigma_{2,ss}^{[\nu]}/d\cos\theta}{d\Sigma_{2,hh}^{[\nu]}/d\cos\theta}
\sim
\left(\frac{N_s}{N_h}\right)^{2-\nu}
\left(\frac{E_s}{E_h}\right)^\nu\,.
\end{align}
Varying $\nu$ thus changes the balance between the multiplicity enhancement of the soft response and the energy flux of the hard component, providing an additional handle to disentangle their contributions.

In HICs, the hydrodynamic and hadronic descriptions are matched on the freeze-out hypersurface, following the Cooper--Frye prescription~\cite{Cooper:1974mv}. Modeling the asymptotic hadrons as non-interacting particles, we write
\begin{align}
T_{\rm had.}^{\mu\nu}(x) = \int\frac{d^3p}{(2\pi)^3p^0}p^\mu p^\nu f(x,p)\,,
\end{align}
where $f(x,p)$ is their distribution, and for simplicity we consider a single hadron species, $p^2=-m_h^2$. Introducing the momentum distribution $f(\p)=\int d^3x\,f(x,p)$, with $\langle\mathcal{N}(E,\nd)\rangle dE\,d\Omega=f(\p)d^3p/(2\pi)^3$, the disconnected contribution to Eq.~\eqref{eq:Nform} reads
\begin{align}
\!\!\!\!\!\!\frac{d\Sigma_2^{[\nu]}}{d\cos\theta}=\frac{1}{2}\!\int_{\p_1,\p_2}\!\!\!\!\!\!f(\p_1)f(\p_2)\ew_2^{[\nu]}(z_1,z_2)\delta\left(\hat{\bf p}_1\cdot \hat{\bf p}_2-\cos\theta\right),
\label{eq:distff}
\end{align}
where $\int_{\p}\equiv\int d^3p/(2\pi)^3$. To illustrate the interplay between the different contributions to the $\nu$-EEC, we model the hard and soft components of the hadron distribution inside the jet. While the qualitative picture discussed above is not expected to depend strongly on the particular form of these distributions, we choose phenomenological parametrizations allowing us to constrain their parameters using event generators. For the hard component, representing the flux of jet particles, we write
\begin{align}
f_h(\p) &= \frac{(2\pi)^3}{p^2}\,\frac{N_h\,\kappa(p)}{{\cal N}_h}\;
\frac{p^{-b}\,e^{-p/\lambda}\,e^{-\kappa(p)(1-\cos\vartheta)}}{2\pi\left[1-e^{-\kappa(p)(1-\cos R)}\right]}\;,
\label{eq:fhard}
\end{align}
where $\vartheta$ is the angle from the jet axis, $R$ is jet radius, and we restrict $\vartheta<R$ and $p>p_{\rm min}$. Here, $\kappa(p)=\kappa_1 p^a$, $\lambda$ sets the characteristic momentum scale, and $b$ controls the low-momentum behavior. The normalization factor ${\cal N}_h(b,\lambda)%=\int_{p_{\rm min}}^\infty dp\,p^{-b}e^{-p/\lambda}
$ ensures that $\int_{\p}f_h(\p)=N_h$, where $N_h$ is the mean multiplicity of the selected hadrons per jet.

For the medium response, we assume a Boltzmann distribution of massless particles boosted along the jet axis,
\begin{equation}
f_s(\p)=(2\pi)^3\,\frac{N_s}{{\cal N}_s}\,
\exp\!\Big[-\frac{\gamma\,p\,(1-v\cos\vartheta)}{T}\Big]\,,
\label{eq:fs}
\end{equation}
where $T$ is the temperature, $v$ is the fluid velocity along the jet axis, and $\gamma=(1-v^2)^{-1/2}$. Here, we restrict only $\vartheta<R$. The normalization factor ${\cal N}_s(T,v)$ ensures that $\int_{\p}f_s(\p)=N_s$, where $N_s$ is the mean multiplicity of the response hadrons inside the jet. We treat $N_s$ as a free parameter, with its range guided by the multiplicity difference in JEWEL with and without recoils.\footnote{In JEWEL, average multiplicity per jet without recoil is $\sim 20$ and with recoil is $\sim 60$.}

To obtain a characteristic set of parameters for $f_h$, we use Pythia~8 for pp collisions at $\sqrt{s}=5.02$ TeV. Final-state hadrons are clustered with the anti-$k_t$ algorithm at $R=1$. For jets with $p_T\in[90,110]$ GeV, we fit the momentum and angular distributions of the constituents with $p>1$ GeV using the parametrization above (see Supplemental Material). We find that $b=0.915$, $\lambda=11.45$~GeV, $\kappa_1=7.79$ and $a=1.109$, together with a mean multiplicity of $N_h=17.43$ hadrons per jet, provide a qualitative fit to both distributions.

\noindent\textbf{Connected contribution to $\nu$-EEC:} At fixed order, $\mathcal{O}(\alpha_s)$, the vacuum E$\nu$C coincides with the $\nu$-EEC, and scales as $1/\theta$, with a coefficient whose magnitude grows as $1/\nu$ for $\nu\to0$. Here, we approximate the perturbative $\nu$-EEC by the resummed E$\nu$C~\cite{Chen:2020vvp}, neglecting quark-gluon mixing in the evolution beyond the first splitting. For a quark jet and at fixed strong coupling $\alpha_s$, this gives
\begin{equation}
\frac{d\Sigma^{[\nu]}_{2,q}}{d\theta}
\approx \frac{d\Sigma^{[\nu]}_{q}}{d\theta}
\approx \frac{\alpha_sC_F}{\pi}
\frac{\hat{\gamma}(1+\nu)}
{\theta^{\,1-\frac{\alpha_sC_F}{\pi}\hat{\gamma}(1+\nu)}}\,,
\label{eq:difresum}
\end{equation}
where $\hat\gamma(j)=\hat\gamma_{qq}(j)+\hat\gamma_{gq}(j)$. Each $\hat\gamma_{ml}(j)$ is given by the $j^{\rm th}$ moment, defined as $\hat\gamma_{ml}(j)=-\int_0^1dx\,x^{j-1}P_{ml}(x)$, with $P_{ml}(x)$ denoting the leading-order splitting functions. Explicitly, $\hat\gamma_{qq}(j)=-\big(\frac32+\frac{1}{j(j+1)}-2(\Psi(j+1)+\gamma_E)\big)$ and $\hat\gamma_{gq}(j)=-\frac{2+j+j^2}{j(j^2-1)}$, where $\Psi(j)$ is the digamma function and $\gamma_E$ is the Euler--Mascheroni constant.

In matter, medium-induced radiation modifies the vacuum distribution, and this perturbative effect must be disentangled from the medium response. Available descriptions of this radiation rely on simplifying assumptions that limit their kinematic range of validity. Therefore it is instructive to compare phenomenological implementations, using the spread in their predictions to gauge the theoretical uncertainty. Following earlier studies of ECs in HICs~\cite{Andres:2022ovj,Barata:2023bhh}, we adopt two approaches that differ in their treatment of the relative transverse motion of the splitting products. The BDMPS-Z splitting probability~\cite{Baier:1996kr,Baier:1996sk,Zakharov:1996fv,Zakharov:1997uu} is obtained in the soft-gluon limit, with the gluon affected by transverse-momentum broadening after its emission and its energy restricted to $\omega<\omega_c=\hat qL^2/2$, where $\hat q$ is the jet quenching parameter and $L$ is the medium length. The semiclassical approximation~\cite{Dominguez:2019ges,Isaksen:2020npj} assumes sufficiently energetic splitting products, neglecting their deflections from the classical trajectories. 

\begin{figure}[t]
\centering
\includegraphics[width=0.75\linewidth]{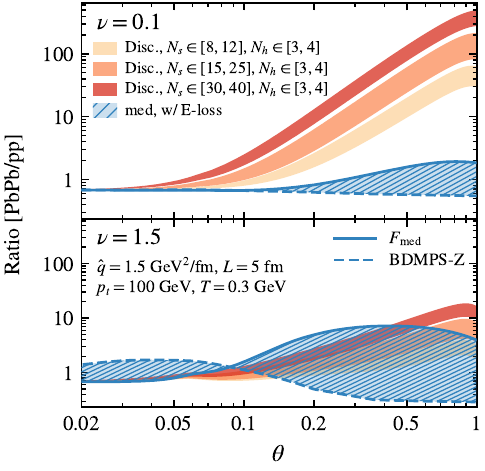}
\caption{Relative contributions to the $\nu$-EEC, normalized to the LL vacuum result. All numerators include the LL vacuum contribution. The blue band additionally includes medium-induced radiation evaluated in the semiclassical (solid) and BDMPS-Z (dashed) approximations, while the orange-to-red bands include the disconnected contribution at $v=0$. Energy loss is accounted for in all perturbative contributions.}
\label{fig:ratio_analytic}
\end{figure}

For each of the two medium-induced $q\to qg$ splitting probabilities~\cite{Singh:2026qsa} given in the Supplemental Material, we approximate the connected contribution to the in-medium $\nu$-EEC by
\begin{align*}
\frac{d\Sigma_2^{[\nu]}}{d\theta}
&\simeq\int_0^1 dz\,\ew_2^{[\nu]}(z,1-z)\,Q_{qg}\nonumber\\
&\hspace{0cm}\times\left[
\frac{\alpha_s C_F}{\pi}
\frac{1+(1-z)^2}
{z\,\theta^{\,1-\frac{\alpha_s C_F}{\pi}\hat\gamma(1+\nu)}}+\frac{d\mathcal{P}^{\rm med}}{dz\,d\theta}
\,\Theta(\omega-\omega_s)
\right]\,,
%\label{eq:medeec}
\end{align*}
where $z=\omega/p_t$ is the gluon energy fraction. Energy loss enters through the quenching weight~\cite{Barata:2023bhh}, $Q_{qg}=Q_q(1-\Theta)+Q_qQ_g\Theta$, where $\Theta=\Theta(\theta-\theta_c)\Theta(\tau_f^{\rm med}-\tau_f)$ selects splittings resolved by the medium, with $\theta_c=2/\sqrt{\hat q L^3}$, $\tau_f=2/[z(1-z)p_t\theta^2]$, and $\tau_f^{\rm med}=\sqrt{2\omega/\hat q}$. The single-parton weights follow from averaging the $p_t$-shifted vacuum production spectrum over the energy-loss distribution~\cite{Baier:2001yt,Salgado:2003gb,Mehtar-Tani:2017web}. For $d\sigma_i/dp^2_t\propto p_t^{-n}$ with $n\simeq6$, this gives
\begin{equation}
Q_i=\exp\!\left[
-\int d\omega\,d^2\boldsymbol{k}\,
\frac{d\mathcal{P}_i^{\rm med}}{d\omega\,d^2\boldsymbol{k}}\,
\left(1-e^{-n\omega/p_t}\right)\right]\,,
\label{eq:Qweight}
\end{equation}
where $\boldsymbol{k}$ is the transverse momentum of the emitted gluon. To evaluate $Q_i$ in both approaches, we use the BDMPS-Z spectrum for gluon radiation from the individual partons, with the phase space for energy loss specified in~\cite{Barata:2023bhh}. In particular, gluons with $\omega<\omega_s=(\alpha_{\rm s}^{\rm med}N_c/\pi)^2\hat \omega_c$ are assumed to thermalize and are therefore excluded from the explicit medium-induced contribution to the correlator. For $\hat q=1.5$~GeV$^2$/fm, $L=5$~fm, $p_t=100$~GeV, $\alpha_{\rm s}=0.11$, $\alpha_{\rm s}^{\rm med}=0.3$, $T=0.5$~GeV, and $R=1$, we find $Q_q=0.676$ and $Q_g=0.414$.

\begin{figure}[t]
\centering
\includegraphics[width=0.7\linewidth]{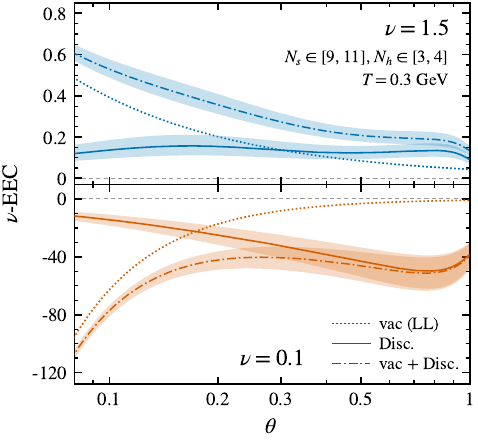}
\caption{Vacuum contribution to the $\nu$-EEC at LL accuracy (dotted), disconnected contribution (solid), and their sum (dash-dotted). The bands correspond to variations of $N_h$ and $N_s$, with $T=0.3$~GeV, $v=0$, and $R=1$.}
\label{fig:model_diss}
\end{figure}

In Fig.~\ref{fig:ratio_analytic}, we show the different contributions to the in-medium $\nu$-EEC normalized to the resummed vacuum result at LL accuracy in Eq.~\eqref{eq:difresum} for $\nu=0.1$ and $\nu=1.5$. The blue bands are bounded by the predictions of the two approaches to medium-induced radiation discussed above, including energy loss. The orange-to-red bands include the disconnected contribution obtained from Eq.~\eqref{eq:distff} with $f=f_h+f_s$, varying the multiplicities of the components at $T=0.3$~GeV and $v=0$. The considered ranges of $N_s$ and $N_h$ are motivated by JEWEL simulations, which yield average jet multiplicities of approximately 60 with recoils and 20 without recoils. While at $\nu=0.1$ the disconnected contribution leads to a pronounced, multiplicity-dependent enhancement of the ratio at large angles, at $\nu=1.5$ its effect becomes comparable to the spread between the perturbative predictions. This contrasting behavior highlights the potential of generalized ECs to disentangle medium response from perturbative jet modifications, even when their contributions overlap in angular space.

\noindent\textbf{JEWEL simulations:} In Fig.~\ref{fig:model_diss}, we show the LL vacuum and disconnected contributions to the $\nu$-EEC, together with their sum. The disconnected contribution is evaluated using Eq.~\eqref{eq:distff} with $f=f_h+f_s$. Its relative importance at large angles increases substantially as $\nu$ decreases. To assess whether this behavior persists for the full E$\nu$Cs, we turn to JEWEL simulations.

\begin{figure}[t]
\centering
\includegraphics[width=0.7\linewidth]{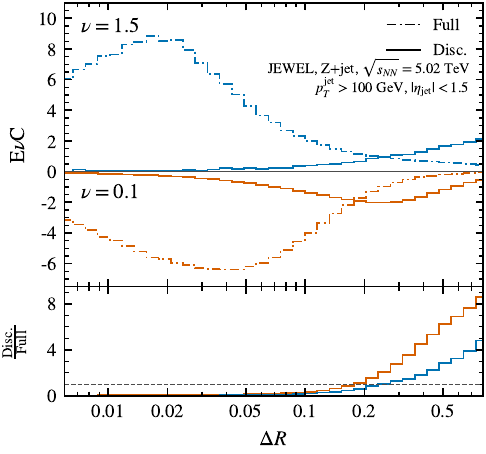}
\caption{Full (dash-dotted) and disconnected (solid) E$\nu$Cs for $\nu=0.1$ (orange) and $\nu=1.5$ (blue), normalized to one, in JEWEL $Z+$jet events with medium recoils. The lower panel shows the ratio of the disconnected to the full E$\nu$C. Jets are selected with $p_T^{\rm jet}>100$~GeV, $R=1$, and $|\eta_{\rm jet}|<1.5$.
}
\label{fig:jeweldiss}
\end{figure}

Using JEWEL 2.6.0~\cite{Zapp:2012ak}, we consider $Z+$jet events at $\sqrt{s_{NN}}=5.02$~TeV, with and without medium recoils~\cite{KunnawalkamElayavalli:2017hxo}. The default medium parameters correspond to the $0$--$10\%$ centrality class, and the integrated background subtraction is applied to events with recoils. We select $Z+$jet events rather than dijets to minimize the hadronic activity associated with the hard scattering. Both the $Z$ boson and the recoiling jet are required to have transverse momenta above $100$~GeV, with $|\eta_Z|<2.5$ and $|\eta_{\rm jet}|<1.5$. Jets are reconstructed using the anti-$k_T$ algorithm implemented in FastJet~\cite{Cacciari:2008gp,Cacciari:2011ma}, with $R=1$. We evaluate the E$\nu$Cs in Eq.~\eqref{eq:jewel} using the method developed in~\cite{Alipour-fard:2024szj}.

\begin{figure}[t]
\centering
\includegraphics[width=0.7\linewidth]{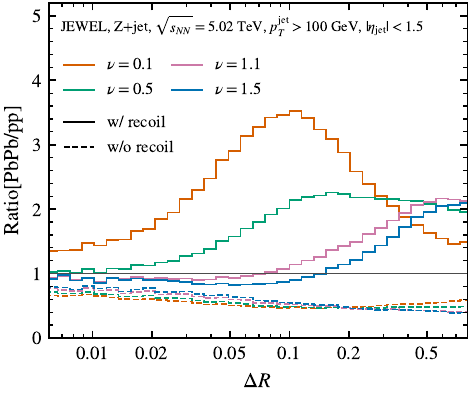}
\caption{Ratio of normalized E$\nu$Cs in PbPb and pp collisions for $\nu=0.1$, $0.5$, $1.1$, and $1.5$ in JEWEL $Z+$jet events with (solid) and without (dashed) medium recoil.}
\label{fig:jewelratio}
\end{figure}

To estimate the disconnected contribution, we employ an event-mixing technique, constructing mixed events by randomly sampling 100 particles from different JEWEL events satisfying the same jet selection criteria. This procedure suppresses intra-jet correlations while preserving the underlying single-particle distributions. As shown in Fig.~\ref{fig:jeweldiss}, the disconnected contribution at $\nu=0.1$ accounts for a sizable fraction of the full E$\nu$C at large angles, while at $\nu=1.5$ it is relatively small, in qualitative agreement with our analytical results in Fig.~\ref{fig:model_diss}. We next consider the ratio of E$\nu$Cs in PbPb and pp collisions, shown in Fig.~\ref{fig:jewelratio}. Including recoil leads to a pronounced enhancement of the ratio at small $\nu$, whereas without recoils the ratio remains below unity. The difference between the two results increases as $\nu$ decreases, consistent with the behavior observed in Fig.~\ref{fig:ratio_analytic}.

\begin{figure}[h]
\centering
\includegraphics[width=0.8\linewidth]{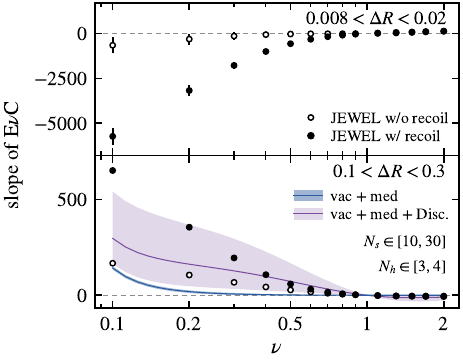}
\caption{Angular slopes of E$\nu$Cs in JEWEL $Z+$jet events with (filled circles) and without (open circles) medium recoils as functions of $\nu$, for $\Delta R\in[0.008,0.02]$ (upper panel) and $\Delta R\in[0.1,0.3]$ (lower panel). The bands in the lower panel show the corresponding $\nu$-EEC slopes in the analytical model.}
\label{fig:slops}
\end{figure}

We further examine the angular slopes of E$\nu$Cs and $\nu$-EECs as functions of $\nu$ in two angular regions, see Fig.~\ref{fig:slops}. We define the slope as $[f_\nu(R_{\max})-f_\nu(R_{\min})]/(R_{\max}-R_{\min})$, where $f_\nu(R)=d\Sigma^{[\nu]}/d\Delta R$ for E$\nu$Cs in JEWEL and $f_\nu(R)=d\Sigma_2^{[\nu]}/d\theta$ for $\nu$-EECs in the analytical model. In both angular regions, the difference between the slopes obtained in JEWEL with and without medium recoils increases substantially as $\nu$ decreases. To understand this behavior in terms of the interplay between perturbative jet modifications and medium response, we compare the corresponding slopes in our analytical model. We restrict this comparison to the larger angular interval, since at smaller angles hadronization effects become essential. The blue band includes the LL vacuum and medium-induced contributions accounting for energy loss, while the purple band additionally includes the disconnected contribution with $f=f_h+f_s$, varying $N_h$ and $N_s$. The increasing importance of the disconnected contribution relative to the perturbative one with decreasing $\nu$ provides a natural explanation for the enhanced sensitivity of the angular slopes to medium recoils observed in JEWEL, consistent with the results in Figs.~\ref{fig:ratio_analytic} and \ref{fig:model_diss}.

\noindent\textbf{Summary:}
In this Letter, we have explored generalized ECs as a tool to disentangle perturbative jet modifications from the medium response in HICs. Focusing on the pair contribution to E$\nu$Cs, we formulated $\nu$-EECs in terms of energy-resolved number flow, allowing for their decomposition into connected and disconnected contributions at generic $\nu$. This decomposition is particularly instructive given the predominantly classical nature of the medium response. For a component carrying total energy $E$ distributed among $N$ particles, the disconnected contribution scales as $N^{2-\nu}(E/p_t)^\nu$. Decreasing $\nu$ thus enhances the contribution of the soft, high-multiplicity medium response relative to configurations in which the energy is carried by a few hard particles. Comparing the disconnected contribution with the perturbative results accounting for medium-induced radiation and energy loss, we have demonstrated that varying $\nu$ provides an additional handle to distinguish medium response from perturbative jet modifications even in regions where their contributions overlap in angle.

Our analytical results are further supported by JEWEL simulations of E$\nu$Cs. As $\nu$ decreases, the disconnected contribution accounts for an increasingly large fraction of the full correlator at large angles. At the same time, the difference between the results with and without medium recoils becomes more pronounced, both in the PbPb/pp ratio and in the angular slopes of the correlators. These observations are consistent with the increasing importance of the medium response relative to perturbative jet modifications at small $\nu$ found in our analytical model. Thus, varying $\nu$ allows one to control the relative sensitivity to these two contributions within a single class of observables. The optimal range of $\nu$ for experimental studies will depend on the associated statistical and systematic uncertainties.

\noindent\textbf{Acknowledgments:}
This work was supported by Fundação para a Ciência e a Tecnologia (FCT), under ERC-PT A-Projects ‘Unveiling’, financed by PRR, NextGenerationEU. LA acknowledge support
by FCT under contract 2021.03209.CEECIND. The work of AVS is supported by the Spanish Ministry of Science, Innovation and Universities through grant PID2025-174203NB-I00 (MICIU/AEI/10.13039/501100011033), by Fundação para a Ciência e a Tecnologia (FCT) through grants 2022.06565.CEECIND and 2023.15319.PEX, and by the Basque Government through grant IT1977-26. AVS also acknowledges support from Ikerbasque, Basque Foundation for Science. 

\bibliographystyle{bibstyle.bst}

\bibliography{EEC_ref.bib}

\clearpage
\onecolumngrid
\section*{Supplemental Material}
Expanding the E$\nu$C defined in Eq.~\eqref{eq:jewel}, the contributions of single particles and of
pairs read as
\begin{align}
\frac{d\Sigma^{[\nu]}}{d\Delta R}=\frac{1}{\sigma}\int d\sigma\,\bigg[&\sum_{i}z_i^{\nu}\,\delta(\Delta R)
+\sum_{i<j}\Big((z_i+z_j)^{\nu}-z_i^{\nu}-z_j^{\nu}\Big)\,\delta(\Delta R-\Delta R_{ij})+\dots\bigg]\,,
\label{eq:nueec_exp}
\end{align}
where the sums run over the particles in the jet and the dots denote the contributions of sets of three or more particles. The first term is the contact term at $\Delta R=0$, while for $\Delta R>0$ the leading contribution is the pair term.
 
\begin{figure}[h]
\centering
\includegraphics[width=0.9\textwidth]{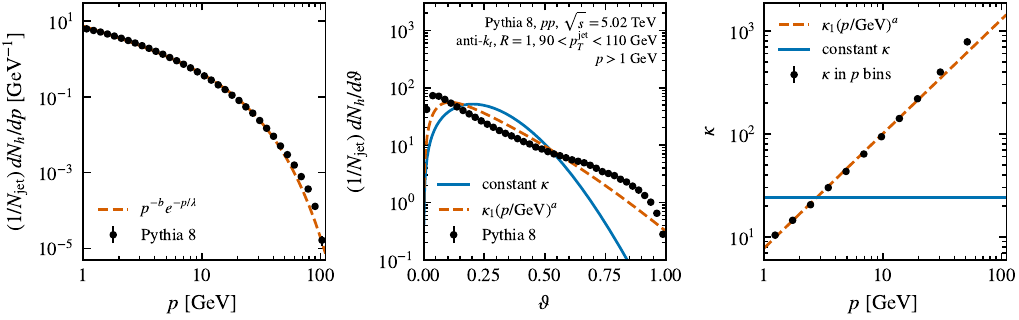}
\caption{Momentum (left) and angular (middle) distributions of hadrons with $p>1$~GeV in anti-$k_t$,
$R=1$ jets with $90<p_T<110$~GeV in Pythia~8 (black points), compared with the fit form of
Eq.~\eqref{eq:fhard} (dashed) and with a momentum-independent $\kappa$ (solid). Right: $\kappa$ fitted
in bins of hadron momentum, compared with $\kappa_1(p/{\rm GeV})^a$ (dashed) and with the constant
$\kappa$ (solid).}
\label{fig:S1}
\end{figure}

\textbf{Jet-hadron distribution:}
The momentum and angular dependence of the hard distribution in Eq.~\eqref{eq:fhard} are fitted
separately, as its angular factor is normalized at each momentum. To this end, we first fix $b$ and
$\lambda$ by an unbinned maximum-likelihood fit of $p^{-b}e^{-p/\lambda}/\mathcal{N}_p$ to the momenta of
all hadrons with $p>p_{\rm min}$ inside jets, and then $\kappa_1$ and $a$ by an unbinned
maximum-likelihood fit of
\begin{equation}
\frac{1}{N_h}\frac{dN_h}{d\cos\vartheta}\bigg|_p=
\frac{\kappa(p)\,e^{-\kappa(p)(1-\cos\vartheta)}}{1-e^{-\kappa(p)(1-\cos R)}},
\end{equation}
to the measured momentum and angle of each hadron. For $R=1$ we find $N_h=17.45$, $b=0.916\pm0.002$,
$\lambda=11.45\pm0.04$~GeV, $\kappa_1=7.80\pm0.02$ and $a=1.110\pm0.001$, from 52826 jets
($\simeq9.2\times10^5$ hadrons). The values of $\kappa$ extracted in bins of hadron momentum follow
$\kappa_1(p/{\rm GeV})^a$, while a momentum-independent $\kappa$ is strongly disfavored, see
Fig.~\ref{fig:S1}. The single-exponential angular profile captures the bulk of the angular distribution for $R=1$, while the deviations in the narrow core and in the tail involve only a small fraction of the hadrons and do not affect our conclusions.

\textbf{Medium-induced emission:}
We use the two approaches for a quark jet of energy $p_t$. In
the semi-classical approximation medium modifies the vacuum splitting probability by the factor
$1+(\alpha_{s,{\rm med}}/\alpha_s)F_{\rm med}(z,\theta)$, which gives
\begin{equation}
\frac{d\Sigma^{[\nu]}_{\rm med}}{d\theta}=\frac{\alpha_{s,{\rm med}}C_F}{\pi\theta}\int_0^1dz\,\big[1-z^\nu-(1-z)^\nu\big]\,
\,\frac{1+(1-z)^2}{z\,}\,F_{\rm med}(z,\theta)\,,
\end{equation}
with
\begin{equation}
F_{\rm med}(z,\theta)=\frac{2}{\tau_f}\int_0^Ldt\left[\frac{4\big(1-e^{-f_1\hat q(L-t)\theta^2t^2/4}\big)}
{f_1\hat q\,\tau_f\,\theta^2t^2}\cos\frac{t}{\tau_f}-\sin\frac{t}{\tau_f}\right]e^{-f_2\hat q\,\theta^2t^3/12}\,,
\label{eq:Fmed}
\end{equation}
$f_1=1-2(1-z)+3(1-z)^2$, $f_2=1+(1-z)^2+2(1-z)/(N_c^2-1)$ and $\tau_f=2/[z(1-z)p_t\theta^2]$. For
$\hat q\to0$ the integral in Eq.~\eqref{eq:Fmed} vanishes and the vacuum result is recovered. In the
BDMPS-Z approach, in the multiple-soft-scattering approximation, the angle of the emitted gluon is
generated by transverse-momentum broadening after its emission,
\begin{equation}
\frac{d\Sigma^{[\nu]}_{\rm med}}{d\theta}=\frac{\alpha_{s,{\rm med}C_F}}{\pi \hat qL}\int_0^{z_{\max}}dz\,
\big[1-z^\nu-(1-z)^\nu\big]\sqrt{8\omega_c\,p_t^3z}\;\theta\;
\Gamma\!\left(0,\frac{z^2p_t^2\theta^2}{\hat qL}\right),
\end{equation}
with $\omega_c=\hat qL^2/2$, $Q_s=\sqrt{\hat qL}$ and $z_{\max}=\min(1,\omega_c/p_t,Q_s/p_t\theta)$, i.e.\ the
gluon energy is limited by $\omega_c$ and its transverse momentum $zp_t\theta$ by $Q_s$. 

\begin{figure}[t]
\centering
\includegraphics[width=0.85\linewidth]{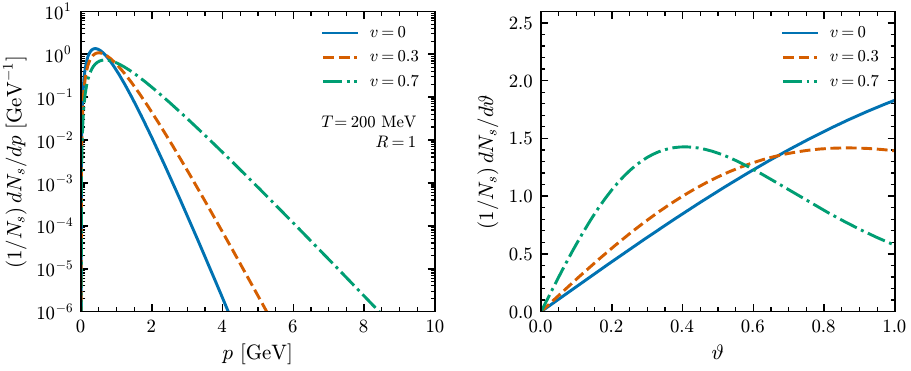}
\caption{Momentum (left) and angular (right) distributions of the response hadrons, using toy model distribution given in Eq.~\eqref{eq:fs} 
for $T=200$~MeV, $R=1$, and $v=0$, $0.3$ and $0.7$, corresponding to
$\langle p_s\rangle\sim 0.50$, $0.8$ and $1.3$~GeV. }
\label{fig:sprofile}
\end{figure}

\begin{figure}[t]
\centering
\includegraphics[width=0.85\linewidth]{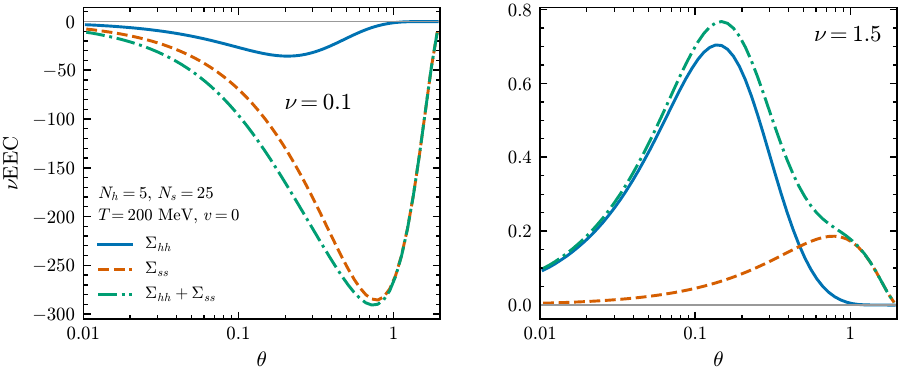}
\caption{Disconnected $\nu$-EEC contributions $\Sigma_{2,hh}^{[\nu]}$ and $\Sigma_{2,ss}^{[\nu]}$ and their sum as a function of the
pair angle $\theta$, for $\nu=0.1$ (left) and $\nu=1.5$ (right). The response is static, $v=0$, with
$N_h=5$, $N_s=25$, $T=200$~MeV and $R=1$.}
\label{fig:sfeec}
\end{figure}

\textbf{Disconnected contributions:}
The disconnected terms are evaluated from Eq.~\ref{eq:distff} with $f=f_h$ and $f_s$, where $f_h$ is the
Pythia fit of Eq.~\ref{eq:fhard} and $f_s$ is the response distribution of Eq.~\eqref{eq:fs}.
Figure~\ref{fig:sprofile} shows the momentum and angular distributions of the response hadrons for
several values of $v$. For $v=0$ the response hadrons are distributed uniformly in solid angle, while increasing $v$ gives them a velocity dependent angular profile. The corresponding average momenta $\langle p_s\rangle=0.5$, $0.8$ and $1.3$~GeV for $v=0$, $0.3$ and $0.7$. Figure~\ref{fig:sfeec} shows the individual disconnected contributions for a static response, $v=0$. 

\end{document}